%% file: main.tex
\documentclass[a4paper,11pt]{article}
\usepackage{pos}
\usepackage{tikz}
\usepackage[normalem]{ulem}

\graphicspath{{figures/}}
\newcommand{\tauint}{\tau_{\mathrm{int}}}

\newcommand{\Ld}{L_{\mathrm{d}}}
\newcommand{\Rcost}{R_{\mathrm{cost}}}

\title{Exploration of parallel tempering on boundary conditions}
\ShortTitle{Exploration of parallel tempering on boundary conditions}

\author*[a]{V\'ictor Granados-Pinto}
\author[b]{Jacob Finkenrath}
\author[a]{Fernando Romero-L\'opez}
\affiliation[a]{Institute for Theoretical Physics, Albert Einstein Center for Fundamental Physics, University of Bern, 3012 Bern, Switzerland}
\affiliation[b]{Department of Physics, University of Wuppertal, 42119 Wuppertal, Germany}

\emailAdd{victor.granadospinto@unibe.ch}
\emailAdd{finkenrath@uni-wuppertal.de}
\emailAdd{fernando.romero-lopez@unibe.ch}

\abstract{
We investigate parallel tempering on boundary conditions (PTBC) as a method to mitigate topological freezing in four-dimensional pure-gauge $\mathrm{SU}(3)$ Yang--Mills theory. 
We compare PTBC with standard hybrid Monte Carlo (HMC) using the integrated autocorrelation time of the squared cooled topological charge.
First, we study how the boundary defect changes the autocorrelation time by simulating chains with different defect sizes and defect coefficients, but without replica exchange.
Based on these results, we choose a defect size and compare PTBC with HMC at five lattice spacings, from $0.0686$ to $0.0458\,\mathrm{fm}$, at approximately fixed physical volume. 
Over this range, autocorrelation times grow by a factor of $17.2(21)$ for HMC and $5.89(54)$ for PTBC, indicating milder topological freezing with PTBC. 
At the finest spacing, PTBC reduces the autocorrelation time by a factor of $16.6(23)$. 
Accounting for its 14 replicas gives an estimated PTBC-to-HMC computational-cost ratio of $0.84(12)$. 
Thus, PTBC's relative efficiency improves toward finer lattices, although a statistically significant computational-cost advantage is not established within the investigated range.
}

\FullConference{The 43rd International Symposium on Lattice Field Theory (Lattice 2026)\\
July 26 to August 1, 2026\\
University of Maryland, College Park, USA\\}

\begin{document}
\maketitle

\input{sections/01-introduction}
\input{sections/02-algorithm}
\input{sections/03-simulation-setup}
\input{sections/04-results}
\input{sections/05-conclusions}
\input{sections/06-acknowledgments}

\bibliographystyle{JHEP}
\bibliography{references}

\end{document}

%% file: sections/01-introduction.tex
\section{Introduction}
\label{sec:introduction}

In lattice QCD simulations, standard Markov chain Monte Carlo algorithms can suffer from topological freezing as the lattice spacing is decreased. 
Transitions between topological sectors become rare, and a chain may remain trapped for a substantial fraction of the simulation.
This poor sampling can bias estimates of observables sensitive to topology and make their statistical uncertainties difficult to assess reliably~\cite{Luscher:2011,Schaefer:2011}.

Open boundary conditions mitigate topological freezing but break translation invariance and introduce boundary effects~\cite{Luscher:2011}.
Parallel tempering on boundary conditions (PTBC) improves topological sampling in a periodic ensemble by exchanging configurations with replicas having progressively weakened couplings across a boundary defect.
Introduced by Hasenbusch for the two-dimensional $CP^{N - 1}$ model~\cite{Hasenbusch:2017}, this strategy was subsequently applied to large-$N$ $\mathrm{SU}(N)$ Yang--Mills theory~\cite{Bonanno:2021} and full QCD~\cite{Bonanno:2024}.

In this work, we investigate PTBC in four-dimensional pure-gauge $\mathrm{SU}(3)$ Yang--Mills theory.
We first study the effect of the defect size and coefficient on topological autocorrelations in simulations without replica exchanges.
We then select a defect size and compare PTBC with standard hybrid Monte Carlo (HMC) across five lattice spacings at approximately fixed physical volume, using the integrated autocorrelation time of the squared topological charge, $\tau_{\mathrm{int}}(Q^{2})$.
To assess whether faster decorrelation compensates for the additional replica updates, we also compare the estimated computational costs of PTBC and HMC.

%% file: sections/02-algorithm.tex
\section{Parallel tempering on boundary conditions}
\label{sec:algorithm}

\subsection{Boundary defect and replica ladder}

\begin{figure}[htbp]
  \centering
  \input{figures/boundary-defect-axes.tex}
  \caption{Sketch of the boundary defect. 
  The highlighted links cross the defect in direction $\mu_d$; $\mu_i$ and $\mu_j$ denote two distinct transverse directions.
  The illustrated defect extent is $L_d=3a$.}
  \label{fig:boundary-defect}
\end{figure}
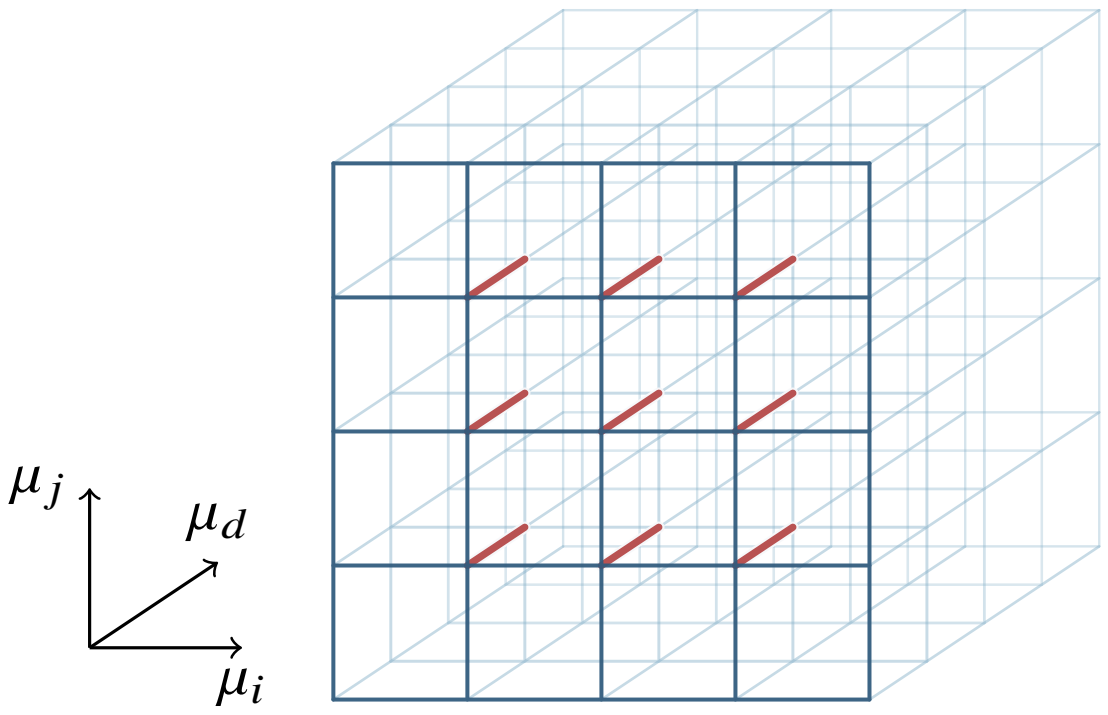

We use the Wilson plaquette action on a lattice with spacing $a$ and physical volume $V = L^{4}$.
The defect is a three-dimensional cubic patch of physical side length $L_{d}$, perpendicular to direction $\mu_{d}$, on the boundary of the lattice (\autoref{fig:boundary-defect}) \cite{Bonanno:2024}.
Interactions across it are modified by evaluating the action on the masked links $K_{\mu}(n) U_{\mu}(n)$, with
\begin{equation}
K_{\mu}(n)
=
\left\{
\begin{aligned}
& c, && \mu = \mu_{d}, \qquad n_{\mu_{d}} = (L/a) - 1, \qquad 0 \leq n_{\mu_{i}} < (L_{d}/a) \quad \forall \mu_{i} \neq \mu_{d},
\\
& 1, && \text{elsewhere}.
\end{aligned}
\right.
\label{eq:defect-mask}
\end{equation}
It is important to note that the mask modifies the action, while the links $U_{\mu}(n)$ remain elements of $\mathrm{SU}(3)$.
The case $c = 1$ preserves translation invariance and corresponds to periodic boundary conditions, while $c = 0$ removes interactions across the defect, realizing open boundaries across this region.
PTBC uses $N_{\mathrm{rep}}$ replicas whose actions differ only in the defect coefficient $c_{r}$, with
\begin{equation}
    1 = c_{1} > \dots > c_{N_{\mathrm{rep}}} = 0,
\end{equation}
and physical measurements are carried out in the periodic replica ($c_{1} = 1$).

\subsection{Update sequence and stationarity}

\begin{figure}[htbp]
  \centering
  \includegraphics[width=\linewidth]{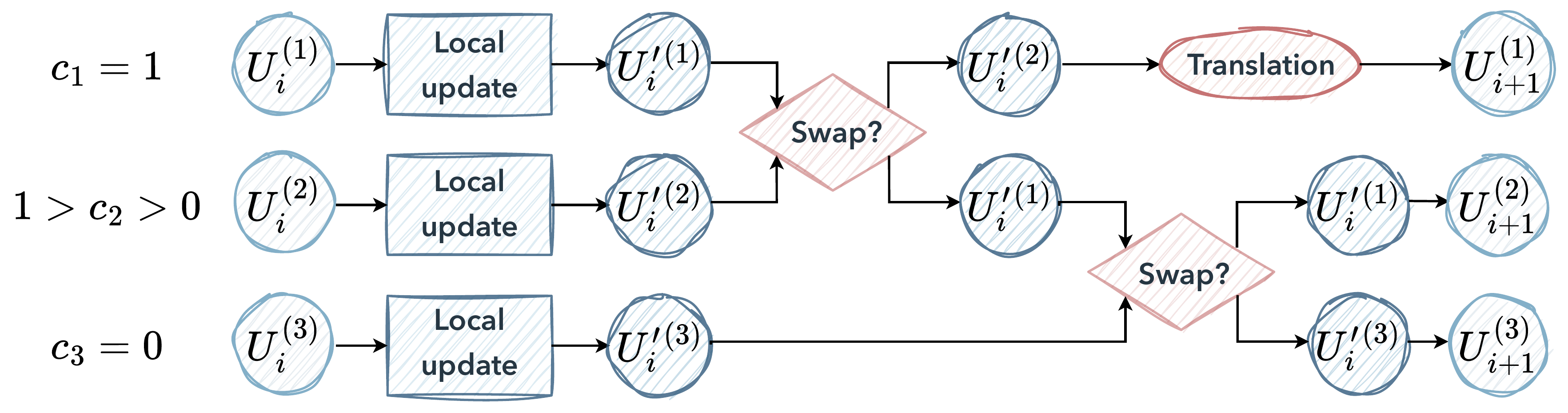}
  \caption{
  Example PTBC update with three replicas, consisting of local updates, neighboring replica swaps and translation of the periodic configuration.
  }
  \label{fig:ptbc-update}
\end{figure}

A complete PTBC update consists of updates within each replica, exchanges between neighboring replicas, and a random translation of the periodic configuration, as illustrated in \autoref{fig:ptbc-update}.
Each replica is updated using its corresponding action, for example with HMC.
For the exchanges between neighboring replicas, different schedules are possible, such as even-odd swapping or sequential exchanges.
In the sequential exchanges used here, the ladder is traversed from $c_{1} = 1$ to $c_{N_{\mathrm{rep}}} = 0$, or in the reverse direction, with equal probability.
Exchanges are then proposed sequentially between adjacent pairs, using the configurations resulting from all preceding accepted exchanges.
For neighboring replicas $r$ and $s = r + 1$, the exchange is accepted with probability
\begin{equation}
P_{\mathrm{swap}}(r, s) = \min\left\{1, \exp{\left(-\Delta S(r,s)\right)} \right\},
\label{eq:swap}
\end{equation}
where
\begin{equation}
\Delta S(r, s) = \left( S^{(r)}[U^{(s)}] - S^{(s)}[U^{(s)}] \right) + \left( S^{(s)}[U^{(r)}] - S^{(r)}[U^{(r)}] \right).
\label{eq:swap-action}
\end{equation}
Here, $S^{(r)}[U]$ denotes the action of configuration $U$ evaluated with coefficient $c_{r}$, and $\Delta S$ is the change in the sum of the two replica actions upon exchanging their configurations. Only plaquettes modified by the defect contribute to this difference. Once the exchange sweep is done, the configuration in the periodic replica is randomly translated. 
Since each operation preserves the product of the replica Boltzmann distributions, their composition preserves this joint distribution without requiring detailed balance of the complete update cycle.

The open defect facilitates changes in topology during updates of the replicas with weakened boundary couplings \cite{Bonanno:2021}. 
Exchanges then transport configurations through the replica ladder, allowing the periodic ensemble to benefit from these topological fluctuations while retaining periodic boundary conditions. 
The translation applied in the periodic replica effectively randomizes the position of the defect relative to the configuration.

%% file: figures/boundary-defect-axes.tex
\begin{tikzpicture}
  \node[anchor=south west,inner sep=0] (defect) at (0,0)
    {\includegraphics[width=0.35\linewidth]{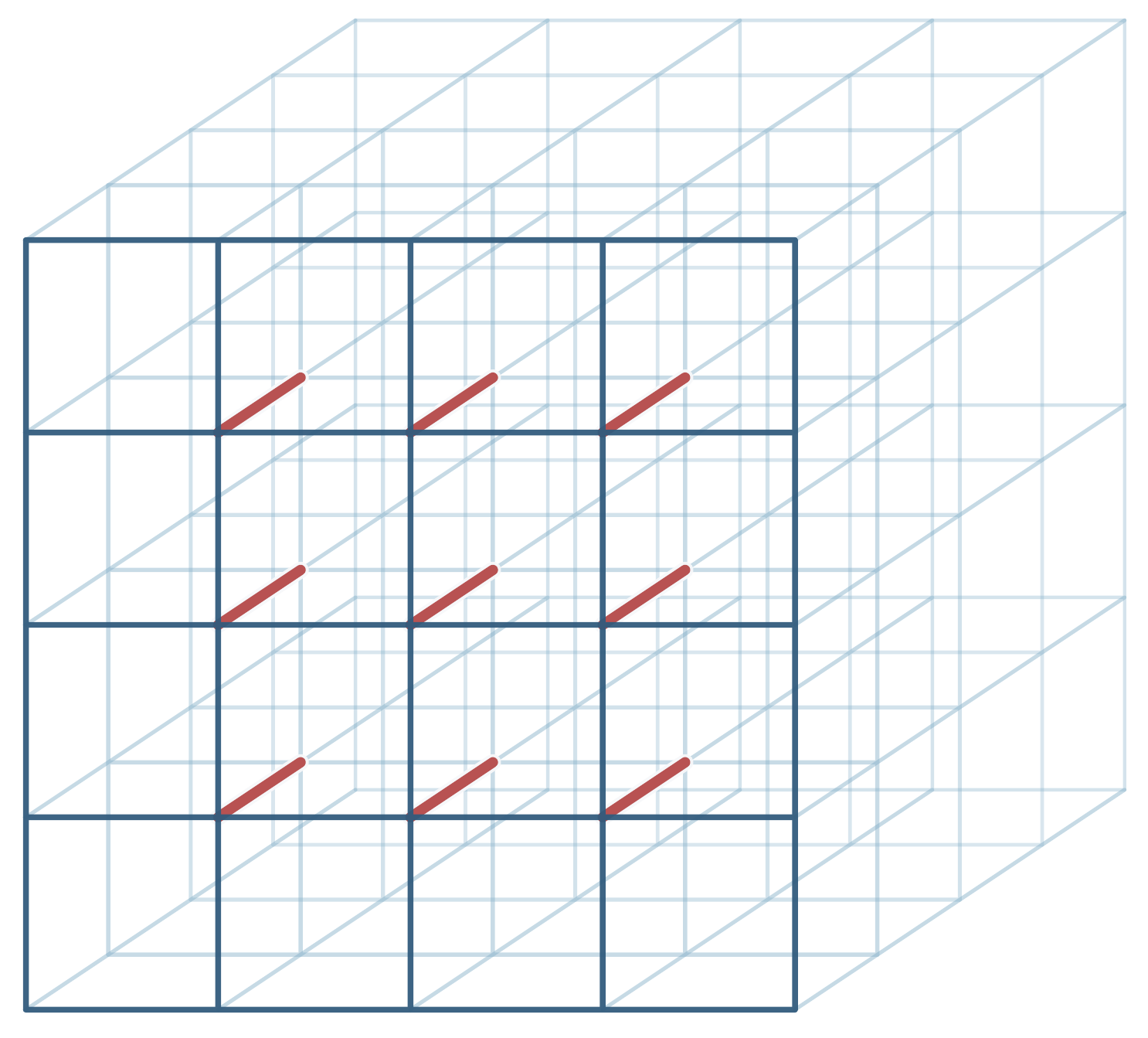}};
  \begin{scope}[x={(defect.south east)},y={(defect.north west)}]
    \coordinate (origin) at (-0.28,0.10);
    \draw[->,semithick] (origin) -- (-0.09,0.10)
      node[below] {$\mu_i$};
    \draw[->,semithick] (origin) -- (-0.28,0.32)
      node[left] {$\mu_j$};
    \draw[->,semithick] (origin) -- (-0.12,0.218)
      node[above] {$\mu_d$};
  \end{scope}
\end{tikzpicture}

%% file: sections/03-simulation-setup.tex
\section{Simulation setup and analysis}\label{sec:setup}

\subsection{Simulation ensembles}

We simulated five lattice sizes at approximately fixed physical volume $V=(1.1\,\mathrm{fm})^4$, with the parameters summarized in \autoref{tab:ensembles}.
The bare couplings and lattice spacings for the four coarser lattices were taken from~\cite{Eichhorn:2024}, while the sequence was extended to $L/a=24$ using the rational scale-setting fit of~\cite{Durr:2007}, with $r_0=0.49\,\mathrm{fm}$.
The HMC updates used a second-order minimum-norm integrator (Eqs. (25) and (31) of~\cite{Omelyan:2003}), a unit trajectory length, and a step size tuned for each case to yield an acceptance rate between $82\%$ and $85\%$.

\begin{table}[htbp]
\centering
\small
\begin{tabular}{rrrrr}
\hline
$L/a$ & $\beta$ & $a\,[\mathrm{fm}]$ & $N_{\mathrm{meas}}^{\mathrm{HMC}}$ & $N_{\mathrm{meas}}^{\mathrm{PTBC}}$ \\
\hline
16 & 6.1802 & 0.0686 & $4.5\,\mathrm{M}$  & $4.5\,\mathrm{M}$ \\
18 & 6.2602 & 0.0610 & $10.3\,\mathrm{M}$ & $7.0\,\mathrm{M}$ \\
20 & 6.3344 & 0.0549 & $8.0\,\mathrm{M}$  & $7.7\,\mathrm{M}$ \\
22 & 6.4035 & 0.0499 & $7.0\,\mathrm{M}$  & $6.9\,\mathrm{M}$ \\
24 & 6.4681 & 0.0458 & $4.4\,\mathrm{M}$  & $4.8\,\mathrm{M}$ \\
\hline
\end{tabular}
\caption{Simulation parameters, approximate lattice spacings and lengths of the post-thermalization HMC and PTBC histories analyzed in \autoref{fig:scaling-cost}.}
\label{tab:ensembles}
\end{table}

To isolate the effect of the boundary defect on topological autocorrelations, we first performed HMC simulations at fixed defect coefficients, without replica exchanges, at $L/a = 16$ and $18$.
We used $c = 0.75, 0.5, 0.25, 0$ with defect sizes $L_d/a = 2, 3, 4, 5$ at $L/a = 16$ and $L_d/a = 3, 4, 5$ at $L/a = 18$, using the periodic HMC histories in \autoref{tab:ensembles} as common $c = 1$ baselines.
Except for $L_d/a = 3, c = 0$, these fixed-$c$ histories contained approximately $0.61$--$0.64$ million measurements at $L/a = 16$ and $0.32$--$0.41$ million at $L/a = 18$.
For $L_d/a = 3, c=0$, we used longer histories with the same measurement counts as the corresponding periodic controls.

We then compared PTBC with periodic HMC at all five lattice sizes.
The PTBC ensembles used a defect extent $L_d/a = 3$ and 14 replicas, yielding swap acceptance rates between $23\%$ and $25\%$ for each neighboring pair.

\subsection{Observables and cost analysis}

We measured the topological charge after 40 cooling sweeps using the plaquette discretization~\cite{Alexandrou:2020} and rounded the result to the nearest integer to define $Q$.
Measurements were taken after every Monte Carlo step: one HMC trajectory for a single chain or one complete PTBC update with one HMC trajectory per replica.

We estimated the integrated autocorrelation time $\tau_{\mathrm{int}}(Q^2)$ and its statistical uncertainty using the $\Gamma$-method~\cite{Wolff:2004}, as implemented in \texttt{pyerrors}~\cite{Joswig:2023}.
The summation window was selected using the automatic prescription of~\cite[Sec.~3.3]{Wolff:2004}, with its control parameter adjusted by inspecting the autocorrelation function and the stability of the running estimate of $\tau_{\mathrm{int}}(Q^2)$.
Autocorrelation times are expressed in units of Monte Carlo steps.

Assuming negligible exchange costs and comparable HMC trajectory costs across all PTBC replicas and the periodic HMC baseline, we estimate the PTBC-to-HMC computational-cost ratio as
\begin{equation}
R_{\mathrm{cost}} = N_{\mathrm{rep}}\,\frac{\tau_{\mathrm{int}}^{\mathrm{PTBC}}(Q^2)}{\tau_{\mathrm{int}}^{\mathrm{HMC}}(Q^2)}.
\label{eq:cost}
\end{equation}
$R_{\mathrm{cost}}<1$ indicates a lower computational cost per effectively independent sample of $Q^2$ for PTBC.

%% file: sections/04-results.tex
\section{Results}
\label{sec:results}

\subsection{Dependence on the boundary defect}
\label{sec:defect}
\begin{figure}[htbp]
  \centering
  \includegraphics[width=\linewidth]{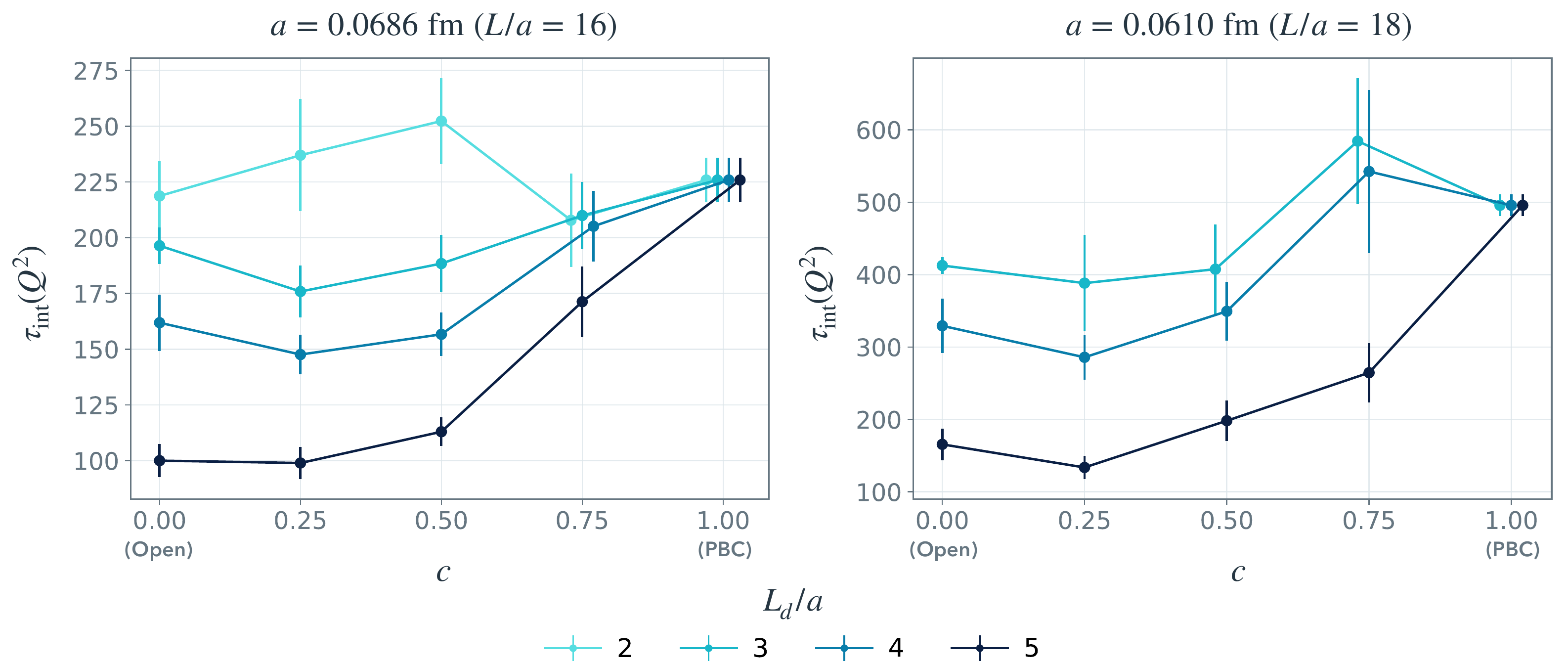}
  \caption{Dependence of $\tauint(Q^2)$ on the fixed boundary parameter $c$ and defect extent $\Ld/a$ at $L/a=16$ (left) and $18$ (right). All chains evolve without replica exchanges.}
  \label{fig:fixed-c-defects}
\end{figure}

\autoref{fig:fixed-c-defects} shows the estimated integrated autocorrelation times of the squared topological charge, $\tau_{\mathrm{int}}(Q^2)$, at five defect coefficients $c$ and several defect extents $L_d/a$. 
The fixed-$c$ chains evolved independently, without exchanges, and were compared with the common periodic HMC control described in Section~\ref{sec:setup}. 
At both lattice spacings, increasing the defect extent reduces the estimated autocorrelation time in the open-defect ensemble, with the larger defects showing a clear reduction relative to periodic boundary conditions. 
This faster decorrelation could improve the sampling of the periodic replica through exchanges in PTBC. 
However, maintaining a fixed target swap acceptance as the defect grows generally requires more interpolating replicas, increasing the computational cost~\cite{Bonanno:2024}. 
Balancing these considerations, we chose $L_d/a=3$ for the lattice-spacing study.

\subsection{Lattice-spacing dependence and cost}
\label{sec:scaling}
\begin{figure}[htbp]
  \centering
  \includegraphics[width=0.49\linewidth]{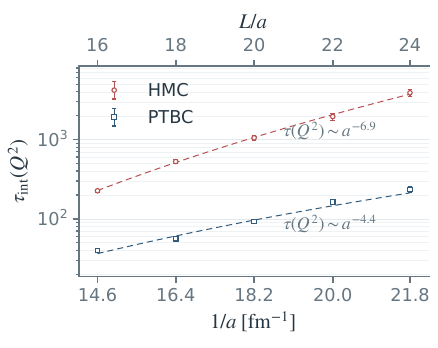}\hfill
  \includegraphics[width=0.49\linewidth]{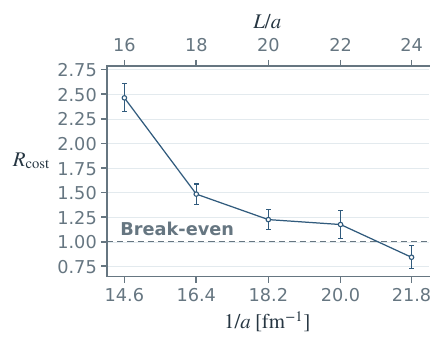}
  \caption{Lattice-spacing dependence of $\tauint(Q^2)$ (left) and the replica-count cost proxy $\Rcost$ (right). 
  The horizontal line marks $\Rcost=1$. 
  Dashed power-law fits illustrate trends over the investigated range.
  }
  \label{fig:scaling-cost}
\end{figure}

The estimated integrated autocorrelation times $\tau_{\mathrm{int}}(Q^2)$ are shown as a function of the lattice spacing in the left panel of \autoref{fig:scaling-cost}. 
At approximately fixed physical volume, autocorrelation times increase toward finer lattices for both algorithms, but remain smaller for PTBC at all five lattice spacings. 
As the lattice spacing decreases from $a=0.0686\,\mathrm{fm}$ to $0.0458\,\mathrm{fm}$, the autocorrelation time grows by a factor of $17.2(21)$ for HMC, compared with $5.89(54)$ for PTBC. 
This weaker growth indicates milder topological freezing for PTBC over the investigated range. 
At the finest spacing, $a=0.0458\,\mathrm{fm}$, the integrated autocorrelation time decreases from $3891(432)$ Monte Carlo steps for HMC to $234(20)$ for PTBC, corresponding to a reduction factor of $16.6(23)$.

To assess whether this reduction compensates for the additional replica updates, the right panel of \autoref{fig:scaling-cost} shows the cost ratio $R_{\mathrm{cost}}$ defined in Section~\ref{sec:setup}. 
Its values decrease monotonically toward finer lattice spacings, from $2.46(14)$ at $a=0.0686\,\mathrm{fm}$ to $0.84(12)$ at $a=0.0458\,\mathrm{fm}$. 
Thus, although HMC is favored at the coarser spacings, PTBC's relative computational efficiency improves toward finer lattices, where topological freezing becomes more severe.
At the finest spacing, the cost ratio corresponds to an estimated cost reduction of $16\%$. 
However, it lies only about $1.3$ standard deviations below the break-even line, indicating comparable estimated costs without establishing a statistically significant advantage for PTBC.

\subsection{Topological histories and autocorrelation functions}
\label{sec:histories}
\begin{figure}[ht!]
  \centering
  \includegraphics[width=0.5\linewidth]{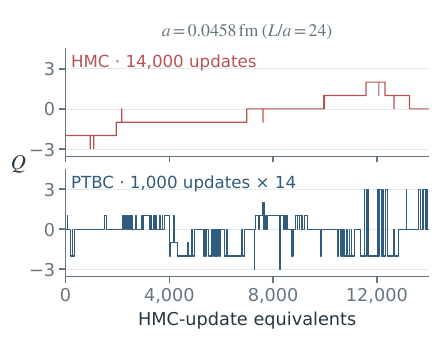}\hfill
  \includegraphics[width=0.5\linewidth]{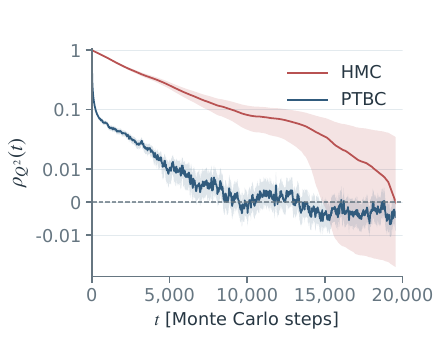}
  \caption{Topological histories (left) and normalized autocorrelation functions of $Q^2$ (right) at ${a=0.0458\,\mathrm{fm}}$, $L/a=24$. 
  Histories use HMC-update equivalents; autocorrelation plots use each algorithm's own Monte Carlo steps.
  The right panel uses a symmetric logarithmic vertical scale, linear for $|\rho|\leq 0.01$.
  Shaded bands show the uncertainties.
  }
  \label{fig:histories-acf}
\end{figure}

\autoref{fig:histories-acf} shows the Monte Carlo histories of $Q$ and the normalized autocorrelation functions of $Q^2$ at $L/a=24$, corresponding to $a=0.0458\,\mathrm{fm}$.
The histories compare 1,000 PTBC steps in the periodic replica with 14,000 HMC steps, accounting for the 14 replica updates in each PTBC step. 
On this common scale of HMC updates, HMC exhibits long intervals in the same topological sector, whereas the periodic PTBC replica changes sector more frequently.
The autocorrelation functions show a rapid initial decrease for PTBC compared with the more gradual decay for HMC. 
Nevertheless, a slowly decaying tail remains for PTBC, indicating that long-lived correlations persist despite the more frequent sector changes.

%% file: sections/05-conclusions.tex
\section{Conclusions and outlook}
\label{sec:conclusions}

In this study we compared the performance of PTBC and HMC in four-dimensional pure-gauge $\mathrm{SU}(3)$ theory. 
By exploring different extents for the defect, we observed that increasing $L_{d} / a$ leads to a reduced integrated autocorrelation time for the open-defect ensemble.
Since larger defects require more replicas at a fixed swap acceptance rate, we chose $L_{d} / a = 3$ for subsequent studies, as a compromise between the defect extent and keeping a reasonable computational cost. 

For this choice, we performed a scaling study for the integrated autocorrelation time of the squared topological charge, $\tau_{\mathrm{int}}(Q^{2})$, at approximately fixed physical volume $V = (1.1 \, \mathrm{fm})^{4}$ for five lattice spacings. 
Our results show that $\tau_{\mathrm{int}}(Q^{2})$ in the periodic PTBC ensemble grows more slowly towards finer lattice spacings than for HMC. 
However, when accounting for the number of replicas in a computational-cost comparison, only the finest lattice spacing, $a = 0.0458 \, \mathrm{fm}$, provided a central value of $R_{\mathrm{cost}} = 0.84(12)$, below break-even. 
Furthermore, since the value is only $1.3$ standard deviations below break-even, the computational advantage at this point is barely statistically significant.

Since $R_{\mathrm{cost}}$ decreases toward finer lattice spacings, we intend to extend the study to $a < 0.0458\, \mathrm{fm}$ to test whether PTBC achieves a statistically significant computational-cost advantage over HMC. 
Furthermore, keeping $L_d/a=3$ implies that the physical size of the defect decreases as the continuum limit is approached.
Therefore, studying the lattice-spacing dependence of $\tau_{\mathrm{int}}(Q^2)$ in the periodic PTBC ensemble at fixed physical defect size $L_{d}$ would help assess how this choice affects topological sampling and computational efficiency~\cite{Bonanno:2021}. 
Finally, normalizing flows could improve exchanges between ensembles with different defect coefficients, potentially reducing the number of replicas and the computational cost of PTBC~\cite{Abbott:2024}.
Related work combines stochastic normalizing flows with nonequilibrium evolution from open to periodic boundary conditions to improve topological sampling~\cite{Bonanno:2026SNF}.

%% file: sections/06-acknowledgments.tex
\acknowledgments
This work was supported by the PASC program, Alpenglue project.
The authors gratefully acknowledge the resources provided by the Swiss National Supercomputing Centre (CSCS) under project ID c36.
Part of the calculations were performed on UBELIX (https://www.id.unibe.ch/hpc). The project was supported by the Eric \& Wendy Schmidt Fund for Strategic Innovation through the CERN Next Generation Triggers project under GA number SIF-2023-004. This project received funding from the European Research Council (ERC) (through “LEEX” GA 101170304).
Funded by the European Union. Views and opinions expressed are, however, those of the author(s) only and do
not necessarily reflect those of the European Union or the European Research Council Executive Agency (ERCEA).
Neither the European Union nor the ERCEA can be held responsible for them.